\documentclass[11pt]{article}
\usepackage[margin=1in]{geometry}
\usepackage{amsmath,amssymb,amsthm}
\usepackage{graphicx}
\usepackage{booktabs}
\usepackage{enumitem}
\usepackage{xcolor}
\usepackage[colorlinks=true, linkcolor=blue!50!black, citecolor=blue!50!black, urlcolor=blue!60!black]{hyperref}
\usepackage{caption}
\usepackage{setspace}
\newtheorem{theorem}{Theorem}
\newtheorem{proposition}[theorem]{Proposition}
\newtheorem{lemma}[theorem]{Lemma}
\newtheorem{corollary}[theorem]{Corollary}
\theoremstyle{definition}
\newtheorem{definition}{Definition}
\newtheorem{assumption}{Assumption}
\newtheorem{remark}{Remark}

\newcommand{\clip}{\operatorname{clip}}
\newcommand{\E}{\mathbb{E}}

\title{Capping Untrusted Evidence:\\ Optimal Scoring When Some Agents Manipulate Freely}
\author{Wai-Lun Lam\\[2pt]\small University of New Haven\\\small\texttt{wlam@newhaven.edu}}
\date{}

\begin{document}
\maketitle

\begin{abstract}
Many evaluations combine evidence the evaluator can verify with evidence the evaluated party
can inflate: on-site interviews and take-home work samples, audited and self-reported income,
verified and stated income on loan applications. Generative AI has made the second kind of
evidence cheap to inflate. We study a principal who commits to a scoring rule that combines a
trusted signal with a manipulable one. Our main result is that when some agents can manipulate
at no cost, the Bayes-optimal rule is a \emph{cap}: use the efficient estimate, but never let it
exceed the trusted signal's estimate by more than an allowance $k^*$. The allowance balances
bias on manipulators against information lost from honest agents; it shrinks as manipulation
spreads and grows with the informativeness of the untrusted evidence. Integrity is therefore
not an external constraint but the optimal policy, and the optimal rule is nonlinear, in
contrast to the linear rules studied in related work. The result extends to manipulation that
depends on quality, to bounded score scales, and, within the family of caps, to costly
manipulation, and the allowance can be calibrated from data. We then impose integrity as a
worst-case guarantee. Bounding scores by the trusted signal plus $k$ again leads to the cap rule,
now for any loss that grows with the distance from the efficient score; bounding every agent's manipulation gain by $k$ leads instead to a
\emph{band rule}, which clips the efficient estimate to a window around the trusted signal and
is a Huber-type robust estimator. Under the band rule, an agent who manipulates inflates exactly to the top
of the band, the optimal window shrinks as manipulation spreads, and the return to genuine
investment is preserved up to $k$, which no linear rule achieves.
\end{abstract}

%======================================================================
\section{Introduction}

Evaluations often rest on two kinds of evidence. Some is \emph{trusted}: produced under
conditions the evaluator controls, such as an on-site interview, a work trial, verified income,
or an audit. Some is \emph{untrusted}: produced by the agent without supervision, such as a
take-home work sample, income stated on a loan application, or a self-reported figure. Untrusted evidence is valuable because it
is plentiful and cheap to collect, and in an honest world it sharpens the evaluation. But it
can be inflated, and generative AI has sharply lowered the cost of inflating many forms of
written and quantitative work. An employer screening applicants can no longer assume that a
polished take-home work sample reflects the applicant's own ability, although an on-site interview
or a work trial still does.

The standard response is to reweight: count the trusted evidence more. This paper argues that
reweighting is the wrong instrument when the goal is a \emph{guarantee}. Any rule that is
linear in the untrusted signal rewards inflation at a constant rate, so the total gain from
inflation is unbounded (or, on a bounded scale, as large as the scale allows). A principal who
wants to promise that no agent can gain more than $k$ points must use a nonlinear rule. We ask
which one, and we find that the same nonlinear rule is optimal even for a principal who wants
no promise at all, only accuracy.

\paragraph{Model and results.} An agent of quality $\theta$ generates a trusted signal
$T = \theta + \varepsilon_T$ and an honest untrusted signal $U_0 = \theta + \varepsilon_U$, and
may report $U = U_0 + m$ with $m \ge 0$ at private cost $\kappa m$. The principal commits to a
scoring rule $s(U, T)$. Absent manipulation, the efficient score is the posterior mean
$W(U, T) = \E[\theta \mid U_0 = U, T]$.

\paragraph{Main result.} Suppose a share $\pi$ of agents can manipulate at no cost. A principal
who minimizes expected squared error, with no constraint, should use the \emph{cap rule}
\[
s^*(u, t) = \min\{W(u, t),\ \E[\theta \mid T = t] + k^*\},
\]
where the allowance $k^*$ solves $\pi k = (1-\pi)\E[(W - \E[\theta \mid T] - k)^+ \mid T]$
(\hyperref[thm:bayes]{Theorem~\ref*{thm:bayes}}). The cap is the best shape because free manipulators always receive
the rule's maximum, so honest scores should follow $W$ up to that maximum and no further; the
allowance trades the bias on manipulators against the information lost from honest agents above
the cap. In the Gaussian case $k^*$ is constant, falls as manipulation spreads, rises with the
informativeness of the untrusted evidence, and, with a diffuse prior, gives exactly the rule
$\min\{W, T + k^*\}$ (\hyperref[cor:gauss]{Corollary~\ref*{cor:gauss}}). Linear rules cannot do this: on an unbounded
scale, any rule linear and increasing in the untrusted signal gives free manipulators an unbounded
score.
\hyperref[sec:robust]{Section~\ref*{sec:robust}} shows that the cap survives the natural objections. If weaker agents are
more likely to manipulate, the cap is anchored at the manipulators' expected quality and tightens
where they are concentrated (\hyperref[prop:select]{Proposition~\ref*{prop:select}}). On a bounded scale the result holds
without unboundedness assumptions, the cap always binds (\hyperref[prop:bounded]{Proposition~\ref*{prop:bounded}}), and in
a calibrated example it lowers the mean squared error by $16$ to $29$ percent relative to the best
linear reweighting rule. With
costly manipulation, the Bayes allowance remains optimal within the family of caps
(\hyperref[prop:capcost]{Proposition~\ref*{prop:capcost}}). A principal who does not know $\pi$ loses little from a
moderate guess and should err toward a smaller allowance.

\paragraph{Integrity as a guarantee.} We then ask what a principal can \emph{promise}, without
knowing $\pi$. We study two integrity requirements.

\begin{enumerate}[label=(\roman*), itemsep=3pt]
\item \textbf{Level integrity}, $s(u, t) \le t + k$: no score exceeds the trusted signal by
more than $k$. The optimal rule for any loss that penalizes distance from $W$ is the
\emph{cap rule} $\min\{W, t + k\}$ (\hyperref[thm:level]{Theorem~\ref*{thm:level}}).
\item \textbf{Gain integrity}: no agent, from any honest starting point, gains more than $k$ by
manipulation. For rules monotone in $u$, this is equivalent to the score varying by at most
$k$ in the untrusted signal (\hyperref[lem:osc]{Lemma~\ref*{lem:osc}}). Under squared loss the optimal rule is a
\emph{band rule}, which clips $W$ to an interval of width $k$ whose location balances
expected shortfall and excess (\hyperref[thm:band]{Theorem~\ref*{thm:band}}). In symmetric environments the band is
centered at the trusted signal: $s = t + \clip(W - t, \pm k/2)$. This is Huber's robust
location estimator applied to the gap between the two signals.
\end{enumerate}

The two notions coincide when honest signals agree, but they differ under noise: the cap rule
bounds \emph{levels} while letting low untrusted signals pull the score down without limit,
so an agent with a poor honest untrusted signal can gain more than $k$ by inflating. The band
rule closes that gap by also bounding the score from below.

We then solve the equilibrium. Under the band rule, an agent either reports honestly or inflates
exactly to the top of the band, and free manipulators always do the latter, so the manipulation
bias is at most $k/2$ (\hyperref[prop:eq]{Proposition~\ref*{prop:eq}}). The principal's loss is convex in $k$,
and the optimal allowance falls as the share of manipulators rises, tending to zero as
manipulation becomes universal and to infinity as it disappears (\hyperref[thm:k]{Theorem~\ref*{thm:k}}). Finally,
under the band rule the expected score of an agent of quality $\theta$ is within $k/2$ of
$\theta$ whatever the agent does, so the return to raising quality is preserved up to $k$
(\hyperref[prop:invest]{Proposition~\ref*{prop:invest}}); in the noiseless case the same holds for the cap rule. A linear rule offers no such protection: an agent who
inflates the untrusted signal to the top of a bounded scale earns only the trusted signal's
weight on each unit of genuine improvement.

\paragraph{Related literature.} The closest work is Frankel and Kartik \cite{frankel2022}. A
designer observes a single manipulable action, which an agent inflates above its natural level
$\eta$ by an amount that grows with its gaming ability and with the slope of the allocation rule;
the designer commits to a \emph{linear} allocation rule and minimizes the expected squared distance
between the allocation and $\eta$. The optimal commitment rule
is flatter than the fixed point: the designer should under-use the manipulable data. Their
model has no non-manipulable signal, restricts attention to linear rules for tractability,
and has continuous gaming ability rather than a group of agents who manipulate at no cost; it
does not produce caps, kinks, or floors. Our results are complementary. A trusted signal is
what makes a nonlinear rule valuable: it gives the principal an anchor against which to bound
the untrusted signal's influence, and once rules may be nonlinear, the optimal response to free
manipulation is a cap rather than a reduced slope (\hyperref[thm:bayes]{Theorem~\ref*{thm:bayes}}). Ball \cite{ball2025} studies optimal linear scoring with
multidimensional manipulable features, and Kleinberg and Raghavan \cite{kleinberg2020} ask when
an evaluation rule induces genuine investment rather than gaming; related work in computer
science studies strategic classification \cite{hardt2016}.

Nonlinear rules do appear in related settings with hard or verifiable evidence. Perez-Richet
and Skreta \cite{perezrichet2022} design tests when an agent can covertly falsify the state at a
cost and show that optimal tests rely on productive falsification; in a broader framework
\cite{perezrichet2024} they find that optimal approval mechanisms are score-based and involve
costly screening. Dasgupta and Xia \cite{dasgupta2025} show that when evidence can be concealed
but not fabricated, the optimal pass/fail test uses an evidence threshold. Those papers study
binary decisions; we study a continuous score that combines a fully trusted signal with a
manipulable one. The restriction that agents can only inflate, $U \ge U_0$, is a form of partial
verifiability in the sense of Green and Laffont \cite{greenlaffont1986}, and free manipulators
resemble the upwardly biased senders of evidence games \cite{hart2017}. With costly misreporting, Kartik \cite{kartik2009} finds inflated messages with pooling
at the top, the communication analogue of manipulators pooling at the cap. We also study worst-case guarantees in the spirit of robust mechanism design
\cite{bergemann2005}. Our problem is related to mechanism design with evidence and costly
verification \cite{benporath2014}, to inspection games \cite{avenhaus2002}, and to signaling
\cite{spence1973}; in those models the principal decides whether to verify, whereas here the
verified signal is given and the question is how to combine it with unverified
information.

Statistically, free manipulators are a form of Huber's $\varepsilon$-contamination
\cite{huber1964} in which the contaminating distribution is chosen strategically, in response to
the rule. Several literatures in statistics and computer science are close in spirit. Efron and Morris \cite{efronmorris1971}
propose \emph{limited translation} rules, which follow a Bayes estimate but never move more than a
fixed distance from the unbiased estimate. The symmetric band rule has exactly this form, with the
trusted signal as the anchor; here, however, the bound is derived from an incentive constraint
rather than from protection against a misspecified prior. Armstrong, Kline and Sun
\cite{armstrong2025} combine a robust, unbiased estimator with a precise but possibly biased one and
propose shrinkage estimators that adapt to the unknown bias; our untrusted signal plays the role of
the biased estimator, with the bias generated by behavior. Charikar,
Steinhardt and Valiant \cite{charikar2017} show that a small trusted sample can be used to extract
information from a large, partly adversarial dataset, and Perote and Perote-Pe\~na
\cite{perote2004} design regression estimators that are immune to manipulation by the agents who
generate the data. Relative to these literatures, our contribution is to derive the cap and the
band as optimal responses to explicit agent behavior, and to show that the same cap is both
Bayes-optimal and the optimal rule under a worst-case integrity guarantee.

%======================================================================
\section{Model}\label{sec:model}

\paragraph{Agents.} An agent has quality $\theta \in \mathbb{R}$, a trusted signal
$T = \theta + \varepsilon_T$, and an honest untrusted signal $U_0 = \theta + \varepsilon_U$,
where $\varepsilon_T$ and $\varepsilon_U$ are noise terms independent of each other and of
$\theta$. The agent observes $(U_0, T)$ and chooses a report $U = U_0 + m$, $m \ge 0$, at cost
$\kappa m$, where $\kappa \in [0, \infty]$ is private and drawn from a distribution $H$
independent of everything else; $\kappa = 0$ is a free manipulator and $\kappa = \infty$ an honest
agent. Manipulation can only inflate.

A leading example is mortgage lending: $\theta$ is the borrower's current income, $T$ is income
verified from past tax records, and $U$ is income stated on the application. Verified income is
reliable but backward-looking, so honest stated income can be the more precise signal of current
income.

\paragraph{Principal.} The principal commits to a scoring rule
$s : \mathbb{R}^2 \to \mathbb{R}$ before reports are made. An agent's payoff is
$s(U, T) - \kappa m$. The \emph{efficient score} is $W(u, t) = \E[\theta \mid U_0 = u, T = t]$,
which the principal would use if no one manipulated. We maintain:

\begin{assumption}\label{ass:mono}
$W(u, t)$ is nondecreasing in $u$, and $\E|W(U_0, T)| < \infty$.
\end{assumption}

Conditional expectations given $T$ are taken in regular versions, and statements made for every
$t$ hold for almost every $t$.

\paragraph{Integrity.} Let $k \ge 0$ be an allowance in score units.

\begin{definition}
A rule $s$ satisfies
\begin{enumerate}[label=(\alph*), itemsep=2pt]
\item \emph{level integrity} if $s(u, t) \le t + k$ for all $(u, t)$;
\item \emph{gain integrity} if $s(u + m, t) - s(u, t) \le k$ for all $(u, t)$ and all
$m \ge 0$.
\end{enumerate}
\end{definition}

Level integrity says the score never exceeds the trusted signal by more than $k$. Gain
integrity says that no agent, whatever its honest signal, can gain more than $k$ by
manipulating. It is a worst-case requirement: it does not depend on the cost distribution
$H$, which the principal may not know.

\begin{lemma}\label{lem:osc}
If $s$ is nondecreasing in $u$, then $s$ satisfies gain integrity if and only if, for every
$t$,
\[
\operatorname{osc}_t(s) := \sup_u s(u, t) - \inf_u s(u, t) \le k ,
\]
where $\operatorname{osc}_t(s)$ is the oscillation of $s$ in the untrusted signal at trusted
signal $t$.
\end{lemma}

\begin{proof}
Gain integrity says that $s(u', t) - s(u, t) \le k$ for all $u \le u'$. For a rule that is
nondecreasing in $u$, the supremum of these differences over $u \le u'$ equals
$\sup_u s(u, t) - \inf_u s(u, t) = \operatorname{osc}_t(s)$.
\end{proof}

\begin{proposition}[Relation between the two notions]\label{prop:relation}
Let $s$ be nondecreasing in $u$ with $s(t, t) = t$ for all $t$. Then gain integrity implies
level integrity. The converse fails: for the linear benchmark $W(u, t) = \alpha u +
(1-\alpha) t$ with $0 < \alpha < 1$, the cap rule $\min\{W, t + k\}$ satisfies level integrity
but has $\operatorname{osc}_t = \infty$.
\end{proposition}

\begin{proof}
If $u \ge t$, gain integrity gives $s(u, t) \le s(t, t) + k = t + k$. If $u < t$, monotonicity
gives $s(u, t) \le s(t, t) = t$. For the converse, $\min\{W, t + k\} \to -\infty$ as
$u \to -\infty$ while its supremum is $t + k$.
\end{proof}

When honest signals agree ($U_0 = T$), only manipulations starting from $u = t$ occur, and the
two notions coincide. With noise,
an agent whose honest untrusted signal is low can gain more than $k$ under the cap rule by
inflating to the cap. Which notion is appropriate depends on whether the principal's promise
concerns \emph{levels} (``no one scores far above what we verified'') or \emph{incentives}
(``no one profits much from inflating'').

%======================================================================
\section{The Bayes-optimal rule when manipulation is free}\label{sec:bayes}

We begin with the main result. Here the principal imposes \emph{no} integrity constraint. It
simply minimizes expected squared error, anticipating manipulation, and we show that the cap
rule, together with a specific allowance, is the optimal response.

\paragraph{Setting.} Costs take two values. A share $\pi \in (0, 1)$ of agents are \emph{free
manipulators}: they can submit any untrusted report $u \in \mathbb{R}$ at no cost, as when
generative AI can produce the untrusted evidence outright. The remaining agents are honest and
report $U_0$. Whether an agent is a manipulator is independent of $(\theta, \varepsilon_T,
\varepsilon_U)$. In this section manipulators may also report below $U_0$; for rules that are
nondecreasing in $u$, which include the optimal rule, this is the same as inflation only. For a
rule $s$, let $M_s(t) = \sup_u s(u, t)$. A free manipulator with trusted
signal $t$ obtains $M_s(t)$. (If the supremum is not attained, manipulators come arbitrarily
close to it; the optimal rule below attains it.) The principal knows $\pi$ and minimizes
\[
R(s) = (1 - \pi)\,\E\big[(s(U_0, T) - \theta)^2\big] + \pi\,\E\big[(M_s(T) - \theta)^2\big]
\]
over rules with $R(s) < \infty$. Write $\mu(t) = \E[\theta \mid T = t]$ for the estimate based on
the trusted signal alone.

\begin{assumption}\label{ass:bayes}
(a) $\E\theta^2 < \infty$. (b) For every $t$, $\sup_u W(u, t) = +\infty$, and conditional on
$T = t$ the efficient estimate $W(U_0, T)$ is unbounded above.
\end{assumption}

Part (b) says that untrusted evidence can always move the efficient estimate up, which holds
in the Gaussian benchmark below. \hyperref[prop:bounded]{Proposition~\ref*{prop:bounded}} shows that it can be dropped on a
bounded scale.

\begin{theorem}[The cap rule is Bayes-optimal]\label{thm:bayes}
Under \hyperref[ass:mono]{Assumptions~\ref*{ass:mono}} and~\ref{ass:bayes}, the rule
\[
s^*(u, t) = \min\big\{W(u, t),\ \mu(t) + k^*(t)\big\}
\]
minimizes $R$, where $k^*(t) > 0$ is the unique solution of
\begin{equation}\label{eq:foc}
\pi\, k = (1 - \pi)\,\E\big[(W - \mu(t) - k)^+ \,\big|\, T = t\big].
\end{equation}
Every minimizer coincides with $s^*$ almost surely on honest reports and gives manipulators the
score $\mu(T) + k^*(T)$ almost surely.
\end{theorem}

\begin{proof}
\emph{Step 1 (decomposition).} Since $W(U_0, T) = \E[\theta \mid U_0, T]$, the error
$\theta - W$ is orthogonal to every square-integrable function of $(U_0, T)$, so for any rule
with finite loss
$\E[(s - \theta)^2] = \E[(s - W)^2] + \E[(W - \theta)^2]$. Likewise
$\E[(M_s(T) - \theta)^2] = \E[(M_s(T) - \mu(T))^2] + \E[(\mu(T) - \theta)^2]$.

\emph{Step 2 (the cap is the best shape).} Fix $s$ and write $M = M_s$. Since
$s(u, t) \le M(t)$, we have $|s - W| \ge (W - M)^+$ pointwise. Hence
\[
R(s) \ \ge\ \Phi(M) := (1 - \pi)\Big[\E(W - \theta)^2 + \E\big((W - M(T))^+\big)^2\Big]
+ \pi\Big[\E(\mu(T) - \theta)^2 + \E\big(M(T) - \mu(T)\big)^2\Big],
\]
with equality if and only if $s = \min\{W, M\}$ almost surely on honest reports. The rule
$\min\{W, M\}$ has supremum exactly $M(t)$ by \hyperref[ass:bayes]{Assumption~\ref*{ass:bayes}}(b), so the bound is
attained.

\emph{Step 3 (the best cap level).} $\Phi$ is minimized by minimizing, for each $t$,
\[
\varphi_t(M) = (1 - \pi)\,\E\big[((W - M)^+)^2 \mid T = t\big] + \pi\,(M - \mu(t))^2 .
\]
This function is strictly convex, with derivative
$\varphi_t'(M) = 2\pi(M - \mu(t)) - 2(1 - \pi)\E[(W - M)^+ \mid T = t]$, which is continuous,
strictly increasing, and tends to $\mp\infty$ as $M \to \mp\infty$. It therefore has a unique
zero $M^*(t)$, which is \eqref{eq:foc} with $k = M^*(t) - \mu(t)$. By
\hyperref[ass:bayes]{Assumption~\ref*{ass:bayes}}(b), $\E[(W - \mu(t))^+ \mid t] > 0$, so $\varphi_t'(\mu(t)) < 0$ and
$k^*(t) > 0$. The function $M^*(t) = \sup\{q \in \mathbb{Q} : \varphi_t'(q) < 0\}$ is measurable,
and \eqref{eq:foc} gives $0 < k^*(t) \le \tfrac{1-\pi}{\pi}\E[|W - \mu(t)| \mid T = t]$, so
$R(s^*) < \infty$. Uniqueness follows from strict convexity and the equality condition in
Step 2.
\end{proof}

The theorem says that a principal who cares only about accuracy, and who knows that some agents
will report whatever maximizes their score, should \emph{cap} the efficient estimate at a fixed
allowance above what the trusted signal alone suggests. Integrity is not imposed; it is the
optimal policy. Condition~\eqref{eq:foc} has a direct reading. Raising the cap by one unit costs
the principal $\pi k$ in bias on manipulators, whose score sits at the cap, and gains
$(1-\pi)\E[(W - \mu - k)^+]$ from honest agents whose efficient score lies above it.

Any rule that is linear and increasing in the untrusted signal gives manipulators an unbounded
score, so the only linear rules with finite loss ignore the untrusted signal altogether. The
optimum is nonlinear, and it strictly improves on ignoring the untrusted signal. That rule scores
every agent $\mu(t)$, which does no better than the cap rule $\min\{W, \mu(t)\}$, and since
$\varphi_t'(\mu(t)) < 0$, raising the cap above $\mu(t)$ strictly lowers the loss.

\begin{corollary}[Gaussian case]\label{cor:gauss}
Let $\theta \sim N(\mu_0, \tau^2)$, $\varepsilon_T \sim N(0, \sigma_T^2)$, and
$\varepsilon_U \sim N(0, \sigma_U^2)$, independent. Then $W$ and $\mu$ are linear, $W - \mu(T)$
is independent of $T$ with variance
$v = \operatorname{Var}(\theta \mid T) - \operatorname{Var}(\theta \mid U_0, T)$, and the
optimal allowance is a constant $k^*$ solving
\[
\pi\, k = (1 - \pi)\Big[\sqrt{v}\,\phi\big(k/\sqrt{v}\big) - k\,\big(1 - \Phi(k/\sqrt{v})\big)\Big],
\]
where $\phi$ and $\Phi$ are the standard normal density and distribution function. The allowance
$k^*$ is strictly decreasing in $\pi$, tends to $0$ as $\pi \to 1$ and to $\infty$ as
$\pi \to 0$, and is strictly increasing in $v$. As $\tau \to \infty$, $\mu(T) \to T$ and
$s^* \to \min\{W, T + k^*\}$.
\end{corollary}

\begin{proof}
Linearity and the constant conditional variance are standard Gaussian facts, and
$v = \operatorname{Var}(W \mid T)$ by the law of total variance. Since $W - \mu(T) \mid T \sim
N(0, v)$, the right side of \eqref{eq:foc} is $(1-\pi)g(k, \sqrt v)$ with
$g(k, \sigma) = \sigma\phi(k/\sigma) - k(1 - \Phi(k/\sigma))$. The function $g$ is positive and
strictly decreasing in $k$, and $\partial g/\partial\sigma = \phi(k/\sigma) > 0$. The left side
$\pi k$ is strictly increasing in $k$ and in $\pi$. The comparative statics follow because the root of an increasing and a decreasing function
moves as stated when either function shifts. As $\tau \to \infty$, $\mu(T) = (\tau^2 T + \sigma_T^2\mu_0) /
(\tau^2 + \sigma_T^2) \to T$.
\end{proof}

The last comparative static is economically natural: the more informative the untrusted
evidence (larger $v$), the more room the principal should give it.

\begin{figure}[t]
\centering
\includegraphics[width=\textwidth]{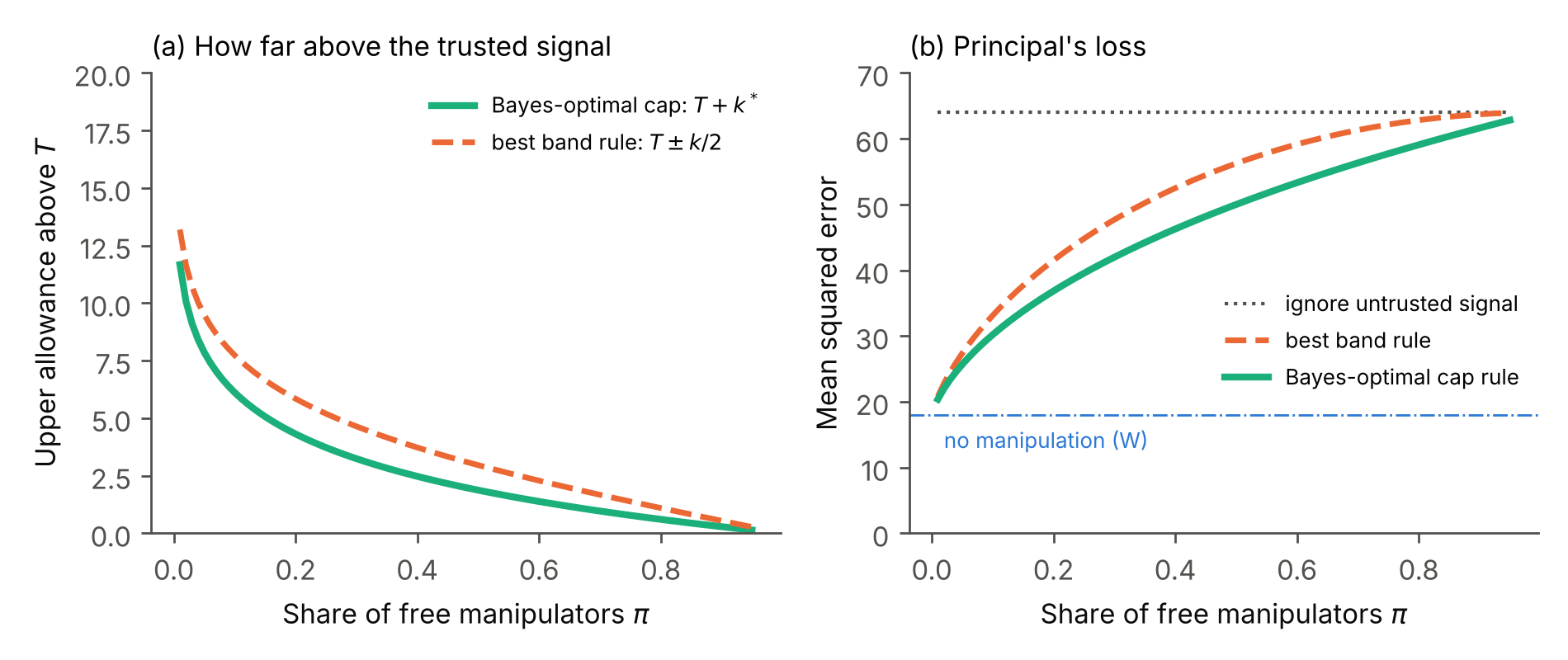}
\caption{The Bayes-optimal cap in the Gaussian benchmark with a diffuse prior, $\sigma_T = 8$,
$\sigma_U = 5$. (a)~How far above the trusted signal each rule lets the score rise: the
Bayes-optimal allowance $k^*$ and the half-width of the best band rule. (b)~The principal's
mean squared error. The Bayes-optimal cap beats the best band rule and ignoring the untrusted
signal for every share of manipulators.}
\label{fig:bayes}
\end{figure}

\paragraph{Numerical illustration.} With $\sigma_T = 8$, $\sigma_U = 5$ and a diffuse prior,
$\sqrt v = 6.78$. The Bayes-optimal allowance is $k^* = 7.9$ when $5\%$ of agents are free
manipulators, $5.1$ at $15\%$, $3.2$ at $30\%$, and $1.9$ at $50\%$ (\hyperref[fig:bayes]{Figure~\ref*{fig:bayes}}).
The resulting mean squared errors are $25.7$, $33.8$, $42.0$, and $50.0$, compared with $64$
from ignoring the untrusted signal and $18.0$ if no one manipulated.

\paragraph{Two rules, two objectives.} The Bayes-optimal rule caps only from above, because
manipulation only pushes up and the principal cares about average accuracy. The band rule of
\hyperref[sec:optimal]{Section~\ref*{sec:optimal}} also bounds the score from below, because gain integrity is a promise
to \emph{every} agent, including honest agents with low untrusted signals who might otherwise
gain more than $k$ by inflating. The Bayesian principal accepts that some such agents could gain
more than $k^*$; the robust principal does not.

%======================================================================
\section{Optimal rules under integrity constraints}\label{sec:optimal}

We evaluate a rule by its distance from the efficient score on honest reports, measured by a
loss $\ell$, and ask for the rule that minimizes it subject to integrity. Equilibrium
manipulation is studied in \hyperref[sec:eq]{Section~\ref*{sec:eq}}.

\subsection{Level integrity: the cap rule}

\begin{theorem}\label{thm:level}
Let $\ell : \mathbb{R} \to [0, \infty)$ satisfy $\ell(0) = 0$, be nonincreasing on
$(-\infty, 0]$ and nondecreasing on $[0, \infty)$. Among all rules satisfying level integrity,
the cap rule $s^{\mathrm{cap}}(u, t) = \min\{W(u, t),\ t + k\}$ minimizes
$\ell\big(s(u, t) - W(u, t)\big)$ at every $(u, t)$, and therefore minimizes
$\E\,\ell\big(s(U_0, T) - W(U_0, T)\big)$ for every distribution of $(U_0, T)$. It is
nondecreasing in $u$, and it is the pointwise largest rule satisfying level integrity and
$s \le W$.
\end{theorem}

\begin{proof}
Fix $(u, t)$. The feasible values are $(-\infty, t + k]$. If $W \le t + k$, the value $W$ is
feasible with loss $0$. Otherwise every feasible $s$ has $s - W \le t + k - W < 0$, and since
$\ell$ is nonincreasing on the negative half-line, the loss is minimized at $s = t + k$.
Monotonicity follows from \hyperref[ass:mono]{Assumption~\ref*{ass:mono}}. Any rule with $s \le W$ and
$s \le t + k$ satisfies $s \le \min\{W, t + k\}$.
\end{proof}

\subsection{Gain integrity: the band rule}

\begin{theorem}\label{thm:band}
Suppose $\E\theta^2 < \infty$. Among rules that are nondecreasing in $u$ and satisfy gain integrity,
the rule
\[
s^{\mathrm{band}}(u, t) = \clip\big(W(u, t),\ a(t),\ a(t) + k\big), \qquad
\clip(x, a, b) = \max\{a, \min\{x, b\}\},
\]
minimizes $\E\big[(s(U_0, T) - W(U_0, T))^2 \mid T = t\big]$ for (almost) every $t$, where $a(t)$ is
any solution of the balance condition
\begin{equation}\label{eq:balance}
\E\big[(a - W)^+ \mid T = t\big] = \E\big[(W - a - k)^+ \mid T = t\big].
\end{equation}
A solution exists for every $t$. If, conditional on $T = t$, the distribution of $W - t$ is
symmetric about $0$, then $a(t) = t - k/2$ solves \eqref{eq:balance} and
\[
s^{\mathrm{band}}(u, t) = t + \clip\big(W(u, t) - t,\ -\tfrac{k}{2},\ \tfrac{k}{2}\big).
\]
\end{theorem}

\begin{proof}
Fix $t$ and a feasible rule $s$. Let $b = \inf_u s(u, t)$; by \hyperref[lem:osc]{Lemma~\ref*{lem:osc}}, every value
$s(u, t)$ lies in $[b, b + k]$. The point of $[b, b + k]$ closest to $W(u, t)$ is
$\clip(W(u, t), b, b + k)$, so
$|\clip(W, b, b + k) - W| \le |s - W|$ at every $u$. The clipped rule is nondecreasing in $u$
(\hyperref[ass:mono]{Assumption~\ref*{ass:mono}}) and varies by at most $k$, so it is feasible and weakly better.
It remains to choose $b$. The conditional loss
\[
J(b) = \E\big[((b - W)^+)^2 + ((W - b - k)^+)^2 \mid T = t\big]
\]
is finite, because $\E W^2 \le \E\theta^2 < \infty$, and convex in $b$, with derivative
$J'(b) = 2\,\E[(b - W)^+ \mid t] - 2\,\E[(W - b - k)^+ \mid t]$, which is nondecreasing, tends
to $-\infty$ as $b \to -\infty$, and tends to $+\infty$ as $b \to +\infty$ (by
\hyperref[ass:mono]{Assumption~\ref*{ass:mono}}, the expectations are finite). Hence $J'$ has a zero, which
minimizes $J$; this is \eqref{eq:balance}. Under symmetry, put $a = t - k/2$: then
$(a - W)^+ = (-(W - t) - k/2)^+$ and $(W - a - k)^+ = ((W - t) - k/2)^+$ have the same
distribution, so \eqref{eq:balance} holds.
\end{proof}

\begin{remark}[Robust statistics]
In the symmetric case the band rule is $t + \psi_{k/2}(W - t)$, where
$\psi_c(x) = \max\{-c, \min\{x, c\}\}$ is Huber's influence function \cite{huber1964}. The
untrusted evidence enters as a bounded-influence correction to the trusted signal.
\end{remark}

\begin{figure}[t]
\centering
\includegraphics[width=0.6\textwidth]{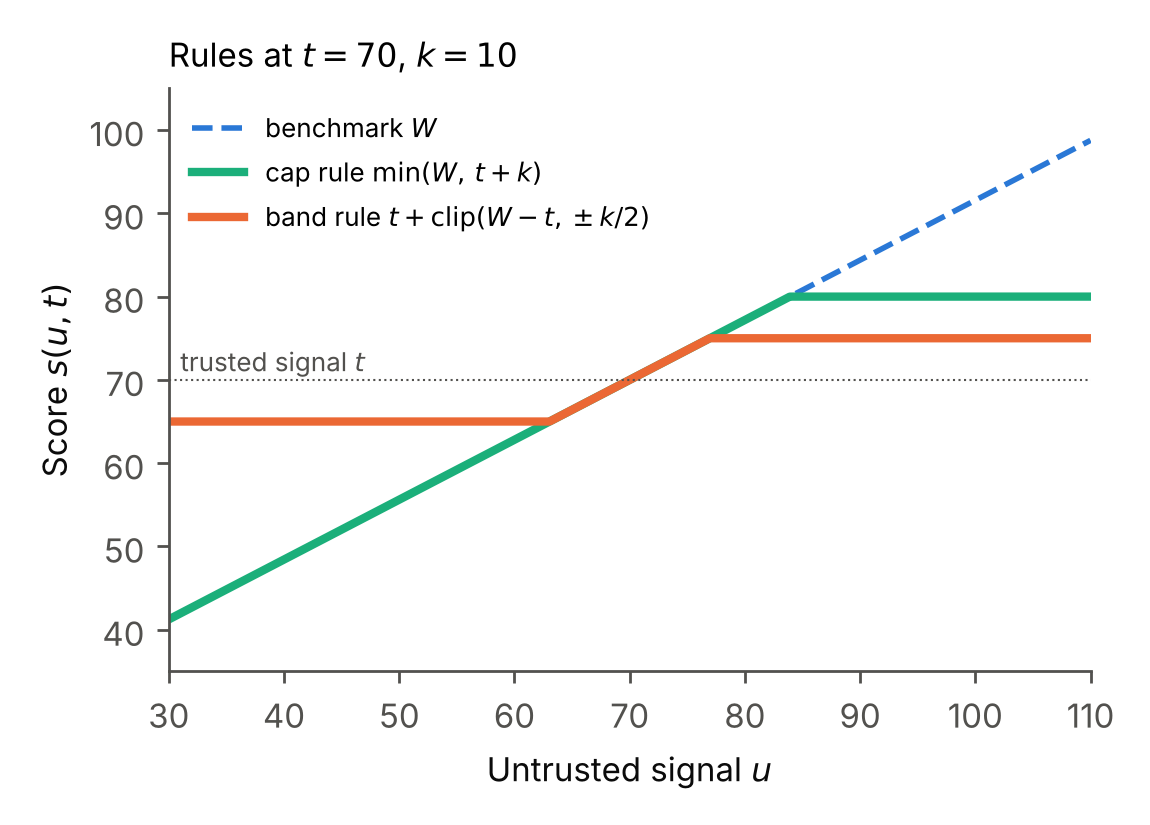}
\caption{Scoring rules as functions of the untrusted signal, at trusted signal $t = 70$, with
$\alpha = 0.72$ and $k = 10$. The cap rule bounds the score above; the band rule bounds the
untrusted signal's influence in both directions.}
\label{fig:rules}
\end{figure}

\paragraph{A Gaussian benchmark.} Suppose $\varepsilon_T \sim N(0, \sigma_T^2)$,
$\varepsilon_U \sim N(0, \sigma_U^2)$, and $\theta$ has a diffuse prior. Then
\[
W(u, t) = \alpha u + (1 - \alpha) t, \qquad
\alpha = \frac{\sigma_T^2}{\sigma_T^2 + \sigma_U^2}, \qquad
\E[(W - \theta)^2] = \Big(\frac{1}{\sigma_T^2} + \frac{1}{\sigma_U^2}\Big)^{-1},
\]
and $W - T = \alpha(\varepsilon_U - \varepsilon_T)$ is independent of $T$ and symmetric. The
band rule is therefore centered at the trusted signal. \hyperref[fig:rules]{Figure~\ref*{fig:rules}} compares the
benchmark, cap, and band rules. The cap rule follows $W$ downward without limit, while the band
rule also bounds the influence of a low untrusted signal.

%======================================================================
\section{Equilibrium manipulation and the choice of $k$}\label{sec:eq}

We now let agents respond. Throughout this section we use the Gaussian benchmark and the
symmetric band rule $s_k(u, t) = t + \clip(\alpha(u - t), \pm k/2)$ with $k > 0$. Write
$\pi = H(\alpha) = \Pr(\kappa < \alpha)$ and assume $H$ has no atom at $\alpha$.

\begin{proposition}[Equilibrium manipulation]\label{prop:eq}
Under $s_k$, an agent with $\kappa > \alpha$ does not manipulate. An agent with $\kappa < \alpha$
either reports honestly or inflates by $\bar m = (T + \tfrac{k}{2\alpha} - U_0)^+$, the amount
needed to reach the top of the band, and receives score $T + k/2$; it does the latter if and only
if $\kappa \bar m \le T + k/2 - s_k(U_0, T)$. This holds for every free manipulator ($\kappa = 0$)
and for every agent with $\kappa < \alpha$ whose honest report lies in or above the band,
$\alpha(U_0 - T) \ge -k/2$. Every agent's manipulation gain is at most $k$, and every agent's score lies in
$[T - k/2,\ T + k/2]$. Under the benchmark rule $W$, an agent with $\kappa < \alpha$ gains
$(\alpha - \kappa)m$ from inflation $m$, which is unbounded.
\end{proposition}

\begin{proof}
Inside the band, the score rises at rate $\alpha$ per unit of inflation and the cost at rate
$\kappa$; below and above the band, the score is flat. An agent with $\kappa > \alpha$ therefore
never gains on net from inflating. For $\kappa < \alpha$, the net payoff falls on the flat stretch below
the band, rises inside it, and falls above it, so the optimum is $m = 0$ or $m = \bar m$, and
$\bar m$ is chosen when the score gain $T + k/2 - s_k(U_0, T)$ covers its cost $\kappa\bar m$. An
agent starting inside the band gains $\alpha\bar m > \kappa\bar m$, and an agent starting above it
has $\bar m = 0$. The bounds follow from the form of $s_k$ and \hyperref[lem:osc]{Lemma~\ref*{lem:osc}}. Under $W$ the net gain is
linear in $m$.
\end{proof}

The principal's mean squared error, conditional on $\theta$, is the same for every $\theta$
because $s_k$ is translation equivariant. Honest agents incur
$\E[(s_k - \theta)^2] = \E[(W - \theta)^2] + D(k)$, where
\[
D(k) = \E\Big[\big(\alpha\,|\varepsilon_U - \varepsilon_T| - \tfrac{k}{2}\big)_+^2\Big],
\]
because $s_k - W$ is a function of $\varepsilon_U - \varepsilon_T$, which is independent of
$W - \theta = \alpha\varepsilon_U + (1-\alpha)\varepsilon_T$ (the two are jointly Gaussian and
uncorrelated by the choice of $\alpha$). Agents who reach the top of the band receive $T + k/2$ and incur $\sigma_T^2 + k^2/4$. As in
\hyperref[sec:bayes]{Section~\ref*{sec:bayes}}, suppose first that every agent with $\kappa < \alpha$ is a free
manipulator, so that $H$ puts no mass on $(0, \alpha)$. The principal's loss is then
\[
R(k; \pi) = (1 - \pi)\Big[\E(W - \theta)^2 + D(k)\Big] + \pi\Big[\sigma_T^2 + \tfrac{k^2}{4}\Big].
\]
With intermediate costs, $R(k; H(\alpha))$ is an upper bound on the loss: a low-cost agent who
stays below the band has $W < T - k/2$ and is scored $T - k/2$, which is closer to $W$, and hence
in conditional expectation to $\theta$, than $T + k/2$. Since $\pi$ depends on $\alpha$ but not on
$k$, the principal can choose $k$ taking $\pi$ as given; $k^*(\pi)$ below minimizes the exact loss
when low-cost agents are free and the upper bound otherwise.

\begin{theorem}[The optimal allowance]\label{thm:k}
For $0 < \pi < 1$, $R(\cdot\,; \pi)$ is convex in $k$ and has a unique minimizer $k^*(\pi) > 0$,
characterized by
\[
(1 - \pi)\,\E\Big[\big(\alpha\,|\varepsilon_U - \varepsilon_T| - \tfrac{k}{2}\big)_+\Big]
= \pi\,\frac{k}{2}.
\]
The optimal allowance $k^*(\pi)$ is strictly decreasing in $\pi$, with $k^*(\pi) \to 0$ as
$\pi \to 1$ and $k^*(\pi) \to \infty$ as $\pi \to 0$.
\end{theorem}

\begin{proof}
$D$ is convex in $k$, as is $k^2/4$, so $R$ is convex. Differentiating under the expectation,
$D'(k) = -\E[(\alpha|\varepsilon_U - \varepsilon_T| - k/2)_+]$, so
$R'(k) = -(1 - \pi)\,\E[(\alpha|\varepsilon_U - \varepsilon_T| - k/2)_+] + \pi k/2$. The first
term is negative and strictly increasing to $0$ in $k$; the second is $0$ at $k = 0$ and
strictly increasing. Hence $R'(0) < 0$ and $R'$ has a unique zero $k^* > 0$. Raising $\pi$
lowers the left side and raises the right side of the first-order condition at every $k$, so
$k^*$ falls. As $\pi \to 1$ the left side tends to $0$ at every $k > 0$, forcing $k^* \to 0$.
As $\pi \to 0$, for any fixed $K$ the right side at $K$ tends to $0$ while the left side stays
positive, so eventually $k^* > K$.
\end{proof}

\begin{figure}[t]
\centering
\includegraphics[width=\textwidth]{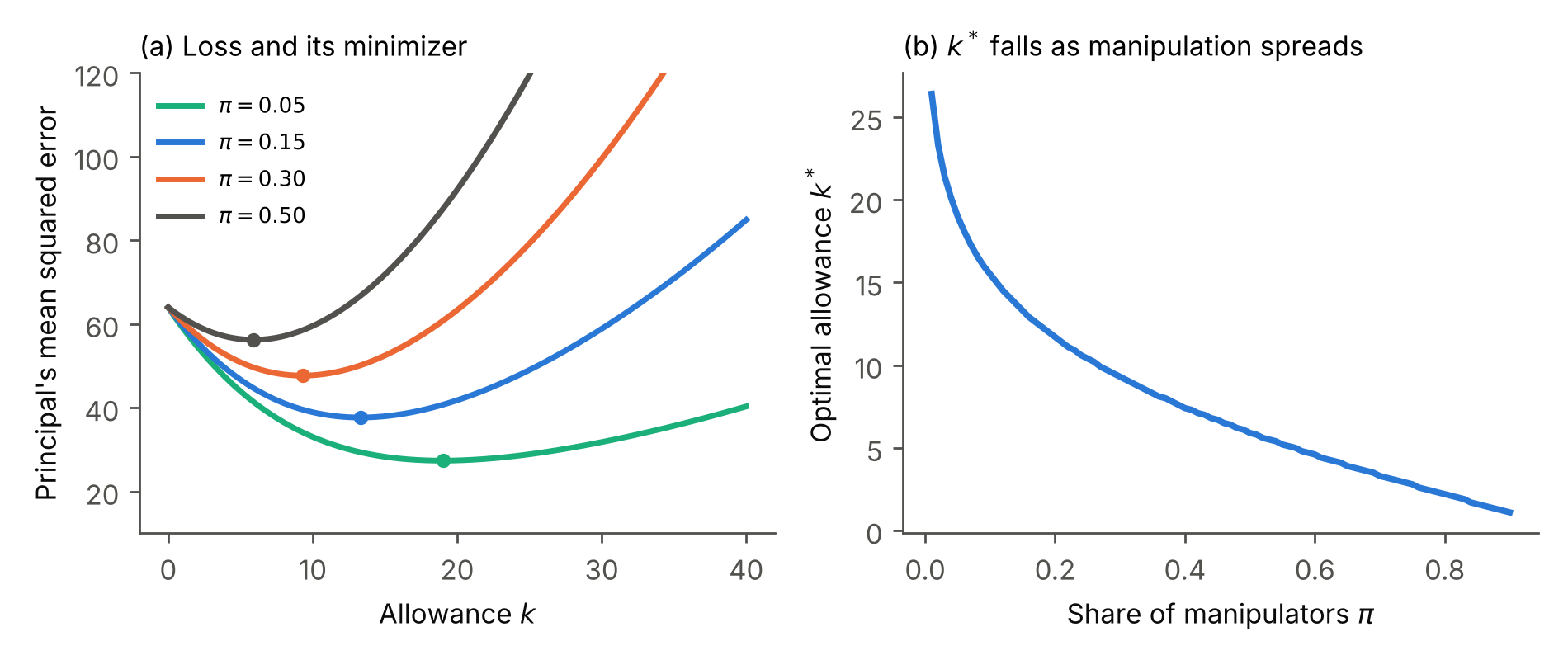}
\caption{The principal's loss in the Gaussian benchmark with $\sigma_T = 8$ and $\sigma_U = 5$
($\alpha = 0.72$), computed by simulation. (a)~Loss as a function of the allowance for four
shares of manipulators; dots mark the minimizers. (b)~The optimal allowance falls as
manipulation spreads.}
\label{fig:choosek}
\end{figure}

\paragraph{Numerical illustration.} With $\sigma_T = 8$ and $\sigma_U = 5$ the efficient score
has mean squared error $18.0$, against $64$ for the trusted signal alone. \hyperref[fig:choosek]{Figure~\ref*{fig:choosek}}
shows the optimal allowance: $k^* \approx 19$ when $5\%$ of agents manipulate, $13$ at $15\%$,
$9$ at $30\%$, and $6$ at $50\%$. Even when half of all agents manipulate, the principal does
better with a small positive allowance than by ignoring the untrusted signal, because the band
lets honest agents' untrusted evidence correct the noise in the trusted signal while bounding
what manipulators can extract.

%======================================================================
\section{Investment}\label{sec:invest}

Suppose agents can also raise their quality $\theta$ at a cost. A rule preserves investment
incentives if a gain in quality translates into a gain in score whatever the agent does with the
untrusted signal.

\begin{proposition}\label{prop:invest}
Under the symmetric band rule, for any manipulation strategy, the expected score of an agent of
quality $\theta$ lies in $[\theta - k/2,\ \theta + k/2]$. Hence for $\theta_1 < \theta_2$ and
any manipulation strategies,
\[
\E[s \mid \theta_2] - \E[s \mid \theta_1] \ \ge\ (\theta_2 - \theta_1) - k .
\]
In the noiseless case ($\varepsilon_T = \varepsilon_U = 0$), the same bound holds for every rule
that is monotone, satisfies $s(t,t) = t$, and satisfies level integrity, including the cap rule.
\end{proposition}

\begin{proof}
By \hyperref[prop:eq]{Proposition~\ref*{prop:eq}}, $|s - T| \le k/2$ for every agent, and $\E[T \mid \theta] =
\theta$. Subtract the bounds at $\theta_2$ and $\theta_1$. In the noiseless case $T = U_0 = \theta$
and every report satisfies $U \ge \theta$, so monotonicity and $s(t,t) = t$ give
$s(U, \theta) \ge \theta$, while level integrity gives $s(U, \theta) \le \theta + k$; hence
$s \in [\theta, \theta + k]$ and the same difference bound follows.
\end{proof}

A linear rule offers no comparable guarantee. On a bounded scale, an agent who inflates the
untrusted signal to the maximum earns only $1 - \alpha$ points of score per point of quality,
so the weight that makes untrusted evidence useful for honest agents is exactly the weight by
which it dulls the investment incentive of manipulators. Under the band rule, the
manipulator's investment incentive is that of an honest agent up to $k$.

%======================================================================
\section{Robustness of the cap and how to use it}\label{sec:robust}

This section shows that the cap of \hyperref[thm:bayes]{Theorem~\ref*{thm:bayes}} survives three natural objections:
manipulation that depends on quality, bounded score scales, and costly rather than free
manipulation. It then discusses the choice of objective, how to choose $k$ without knowing $\pi$,
and how to calibrate $k$ from data.

\subsection{Manipulation that depends on quality}

\hyperref[thm:bayes]{Theorem~\ref*{thm:bayes}} assumes that whether an agent manipulates is independent of its quality.
In lending, borrowers with weaker finances may be more likely to overstate their income. Let $D \in \{0, 1\}$
indicate a free manipulator and allow $(\theta, \varepsilon_T, \varepsilon_U, D)$ to have an
arbitrary joint distribution. Write
\[
\rho(t) = \Pr(D = 1 \mid T = t), \quad
W_h(u, t) = \E[\theta \mid U_0 = u, T = t, D = 0], \quad
\mu_m(t) = \E[\theta \mid T = t, D = 1]
\]
for the local share of manipulators, the efficient score among honest agents, and the expected
quality of manipulators with trusted signal $t$. The loss is
$R(s) = \E\big[(1 - D)(s(U_0, T) - \theta)^2\big] + \E\big[D\,(M_s(T) - \theta)^2\big]$.

\begin{assumption}\label{ass:select}
(a) $\E\theta^2 < \infty$. (b) $0 < \rho(t) < 1$ for every $t$. (c) $W_h(u, t)$ is nondecreasing
in $u$ with $\sup_u W_h(u, t) = +\infty$, and conditional on $T = t$ and $D = 0$, $W_h(U_0, T)$ is
unbounded above.
\end{assumption}

\begin{proposition}[Selection into manipulation]\label{prop:select}
Under \hyperref[ass:select]{Assumption~\ref*{ass:select}}, the rule
\[
s^{\mathrm{sel}}(u, t) = \min\big\{W_h(u, t),\ \mu_m(t) + k^{\mathrm{sel}}(t)\big\}
\]
minimizes $R$, where $k^{\mathrm{sel}}(t) > 0$ is the unique solution of
\begin{equation}\label{eq:focsel}
\rho(t)\,k = \big(1 - \rho(t)\big)\,\E\big[(W_h - \mu_m(t) - k)^+ \,\big|\, T = t,\ D = 0\big].
\end{equation}
If $D$ is independent of $(\theta, \varepsilon_T, \varepsilon_U)$, then $\rho \equiv \pi$,
$W_h = W$, $\mu_m = \mu$, and the proposition reduces to \hyperref[thm:bayes]{Theorem~\ref*{thm:bayes}}.
\end{proposition}

\begin{proof}
Since $W_h = \E[\theta \mid U_0, T, D = 0]$, the error $\theta - W_h$ is orthogonal to every
square-integrable function of $(U_0, T)$ on the event $\{D = 0\}$, so
$\E[(1 - D)(s - \theta)^2] = \E[(1 - D)(s - W_h)^2] + \E[(1 - D)(W_h - \theta)^2]$. Likewise
$\E[D(M_s(T) - \theta)^2] = \E[D(M_s(T) - \mu_m(T))^2] + \E[D(\mu_m(T) - \theta)^2]$. Since
$s \le M_s$, $(1 - D)(s - W_h)^2 \ge (1 - D)\big((W_h - M_s(T))^+\big)^2$, with equality if and
only if $s = \min\{W_h, M_s\}$ almost surely on honest reports; by \hyperref[ass:select]{Assumption~\ref*{ass:select}}(c)
that rule attains the supremum $M_s(t)$. Conditioning on $T$, it remains to minimize, for each $t$,
\[
\varphi^{\mathrm{sel}}_t(M) = \big(1 - \rho(t)\big)\,\E\big[((W_h - M)^+)^2 \mid T = t, D = 0\big]
+ \rho(t)\,(M - \mu_m(t))^2,
\]
which is strictly convex because $\rho(t) > 0$. Its derivative is continuous, strictly increasing,
and tends to $\mp\infty$ as $M \to \mp\infty$, so it has a unique zero, which is \eqref{eq:focsel}
with $k = M - \mu_m(t)$. At $M = \mu_m(t)$ the derivative equals
$-2(1 - \rho(t))\E[(W_h - \mu_m(t))^+ \mid t, D = 0] < 0$ by \hyperref[ass:select]{Assumption~\ref*{ass:select}}(c), so
$k^{\mathrm{sel}}(t) > 0$. Measurability follows as in the proof of
\hyperref[thm:bayes]{Theorem~\ref*{thm:bayes}}. The loss is finite: since
$\varphi^{\mathrm{sel}}_t(M^*(t)) \le \varphi^{\mathrm{sel}}_t(\mu(t))$ for every $t$, the loss of
$s^{\mathrm{sel}}$ is at most that of $\min\{W_h, \mu(T)\}$, which is at most that of the rule
$s = \mu(T)$, namely $\E(\mu(T) - \theta)^2 \le \mathrm{Var}\,\theta < \infty$.
\end{proof}

Relative to \hyperref[thm:bayes]{Theorem~\ref*{thm:bayes}}, three things change. The cap is anchored at $\mu_m(t)$, the expected quality of the
\emph{manipulators} with trusted signal $t$, rather than at $\mu(t)$; the weight $\pi$ becomes the
local share $\rho(t)$; and honest agents are scored by $W_h$. If manipulators are weaker, the cap
tends to sit lower where manipulators are concentrated; where they are rare it can sit slightly
higher, because the local share $\rho(t)$ falls.

\begin{table}[h]
\centering\small
\renewcommand{\arraystretch}{1.15}
\begin{tabular}{ccccc}
\toprule
Trusted signal $t$ & $\rho(t)$ & $\mu_m(t)$ & Cap with selection & Cap without selection \\
\midrule
55 & 0.31 & 58.9 & 63.0 & 66.4 \\
65 & 0.19 & 65.0 & 70.4 & 72.5 \\
75 & 0.12 & 71.1 & 77.8 & 78.6 \\
85 & 0.07 & 77.2 & 85.1 & 84.7 \\
\bottomrule
\end{tabular}
\caption{Cap level $\mu_m(t) + k^{\mathrm{sel}}(t)$ in a two-group example: honest agents have
$\theta \sim N(75, 10^2)$, manipulators $\theta \sim N(65, 10^2)$, $15\%$ of agents manipulate,
$\sigma_T = 8$, $\sigma_U = 5$. The last column gives the cap when both groups have mean $75$.}
\label{tab:select}
\end{table}

\hyperref[tab:select]{Table~\ref*{tab:select}} illustrates. When manipulators are ten points weaker on average, the cap is
up to three and a half points lower for agents with low trusted signals, where manipulators are
common, about two points lower at $t = 65$, under one point lower at $t = 75$, and slightly higher at the top, where manipulators
are rare and the weight $\rho(t)$ is small.

\subsection{Bounded score scales}

\hyperref[ass:bayes]{Assumption~\ref*{ass:bayes}}(b) requires the efficient score to be unbounded above, which fails on any
bounded scale, such as a credit score or a rating from $0$ to $100$. The cap result does not need it.

\begin{proposition}[Bounded scale]\label{prop:bounded}
Suppose honest untrusted signals and all reports lie in $\mathcal{U} = [u_{\min}, u_{\max}]$, free
manipulators choose any $u \in \mathcal{U}$, $W(\cdot, t)$ is nondecreasing on $\mathcal{U}$,
$\E\theta^2 < \infty$, and for each $t$ the efficient score $W(U_0, T)$ is not almost surely
constant given $T = t$. Then the conclusion of \hyperref[thm:bayes]{Theorem~\ref*{thm:bayes}} holds without
\hyperref[ass:bayes]{Assumption~\ref*{ass:bayes}}(b). Moreover, with $\bar W(t) = W(u_{\max}, t)$,
\[
\mu(t) < \mu(t) + k^*(t) < \bar W(t)
\]
for every $t$, so the cap binds for a positive share of honest agents at every trusted signal, and
the efficient rule $W$ is strictly worse than $s^*$.
\end{proposition}

\begin{proof}
Steps 1 and 2 of the proof of \hyperref[thm:bayes]{Theorem~\ref*{thm:bayes}} use only $s \le M_s$, so $R(s) \ge \Phi(M_s)$
still holds, and the function $\varphi_t$ of Step 3 is strictly convex. Since
$\mu(t) = \E[W(U_0, T) \mid T = t]$ and $W$ is not a.s.\ constant given $T = t$, we have
$\mu(t) < \bar W(t)$ and $\E[(W - \mu(t))^+ \mid T = t] > 0$. Hence
$\varphi_t'(\mu(t)) = -2(1 - \pi)\E[(W - \mu(t))^+ \mid t] < 0$ and
$\varphi_t'(\bar W(t)) = 2\pi(\bar W(t) - \mu(t)) > 0$, because $(W - \bar W(t))^+ = 0$. The unique
zero $M^*(t)$ therefore lies in $(\mu(t), \bar W(t))$. The rule $\min\{W, M^*\}$ attains its
supremum $M^*(t)$ at $u_{\max}$, so the bound is attained. If $\Pr(W > M^*(t) \mid t) = 0$, the
first-order condition would force $M^*(t) = \mu(t)$, a contradiction; so the cap binds with positive
probability. Finally, $W = \min\{W, \bar W\}$ has loss $\Phi(\bar W)$, and
$\varphi_t(\bar W(t)) > \varphi_t(M^*(t))$ for every $t$ by strict convexity.
\end{proof}

On a bounded scale a linear rule has finite loss, but the proposition shows that the cap still
outperforms it: when some agents manipulate freely, the efficient estimate should always be capped below
its maximum. \hyperref[tab:linear]{Table~\ref*{tab:linear}} measures the size of the gain against the natural alternative,
the best \emph{reweighting} rule $a + bU + cT$, whose coefficients are chosen to minimize the same
loss. The cap lowers the mean squared error by $16$ to $29$ percent relative to the best
reweighting rule. The reason is visible in the weights: to limit what manipulators can extract,
the best linear rule must shrink the weight $b$ on the untrusted signal toward zero as manipulation
spreads, discarding honest agents' information, whereas the cap keeps that information up to the
allowance.

\begin{table}[h]
\centering\small
\renewcommand{\arraystretch}{1.15}
\begin{tabular}{cccccc}
\toprule
Share of & Ignore & Best reweighting & Best cap & Reduction & No \\
manipulators $\pi$ & untrusted signal & (weight $b$) & (allowance $k$) & vs.\ reweighting & manipulation \\
\midrule
$0.05$ & $39.0$ & $26.2$ ($0.35$) & $19.2$ ($5.7$) & $27\%$ & $15.3$ \\
$0.15$ & $39.0$ & $32.8$ ($0.19$) & $23.4$ ($3.6$) & $29\%$ & $15.3$ \\
$0.30$ & $39.0$ & $36.0$ ($0.11$) & $27.6$ ($2.3$) & $23\%$ & $15.3$ \\
$0.50$ & $39.0$ & $37.6$ ($0.07$) & $31.8$ ($1.3$) & $16\%$ & $15.3$ \\
\bottomrule
\end{tabular}
\caption{Mean squared error on a bounded scale. Quality $\theta \sim N(70, 10^2)$, $\sigma_T = 8$,
$\sigma_U = 5$; honest untrusted reports are censored to $[0, 100]$ and free manipulators report
$100$. The reweighting rule $a + bU + cT$ is fitted by weighted least squares on honest and
manipulated reports; the cap is $\min\{W, \mu(T) + k\}$ with a constant $k$ chosen numerically. Monte Carlo
with $10^7$ draws; the first column is exact.}
\label{tab:linear}
\end{table}

\subsection{Costly manipulation within the cap family}

Free manipulation is an extreme case. In the Gaussian benchmark with a diffuse prior and linear
costs $\kappa \sim H$, as in \hyperref[sec:eq]{Section~\ref*{sec:eq}}, the cap family behaves exactly as under free
manipulation.

\begin{proposition}[Caps under costly manipulation]\label{prop:capcost}
Let $W = \alpha u + (1 - \alpha)t$, let $H$ have no atom at $\alpha$, and put $\pi = H(\alpha)$.
Under the cap rule $s_k^{\mathrm{cap}} = \min\{W, T + k\}$, every agent with $\kappa < \alpha$
obtains the score $T + k$, and every agent with $\kappa > \alpha$ reports honestly. The principal's
loss is therefore
\[
R^{\mathrm{cap}}(k) = (1 - \pi)\Big[\E(W - \theta)^2 + \E\big((W - T - k)^+\big)^2\Big]
+ \pi\big(\sigma_T^2 + k^2\big),
\]
the loss of \hyperref[thm:bayes]{Theorem~\ref*{thm:bayes}} restricted to caps, and it is minimized at the allowance
$k^*(\pi)$ of \hyperref[cor:gauss]{Corollary~\ref*{cor:gauss}}.
\end{proposition}

\begin{proof}
For a report $u$ below the kink $T + k/\alpha$, the score rises at rate $\alpha$; above it, the
score is flat. An agent with $\kappa < \alpha$ therefore inflates to the kink if it starts below it
and does not inflate otherwise; in both cases its score is $T + k$. An agent with $\kappa > \alpha$
gains $\alpha - \kappa < 0$ per unit of inflation below the kink and nothing above it, so it reports
honestly. Since $\kappa$ is independent of everything else, manipulators incur
$\E(T + k - \theta)^2 = \sigma_T^2 + k^2$ and honest agents incur
$\E(W - \theta)^2 + \E((W - T - k)^+)^2$ by Step 1 of the proof of \hyperref[thm:bayes]{Theorem~\ref*{thm:bayes}}. The
last claim is \hyperref[cor:gauss]{Corollary~\ref*{cor:gauss}} with $\mu(T) = T$.
\end{proof}

Whether a cap is the best shape of all when manipulation is costly is left for future work
(\hyperref[sec:conclusion]{Section~\ref*{sec:conclusion}}). The proposition shows that the Bayes allowance is the right
allowance for a cap under any linear cost distribution, with $\pi$ the share of agents whose
cost is below the weight on the untrusted signal. Compared with the band of
\hyperref[prop:eq]{Proposition~\ref*{prop:eq}}, manipulators under the cap sit $k$ rather than $k/2$ above the trusted
signal, but honest agents with low untrusted signals are scored exactly by $W$.

\subsection{The choice of objective}

Squared error matters only for the size of the allowance, not for the shape of the rule.
\hyperref[thm:level]{Theorem~\ref*{thm:level}} already holds for every loss that increases with distance from $W$. The
argument of \hyperref[thm:bayes]{Theorem~\ref*{thm:bayes}} also extends to any loss $\ell(s - \theta)$ with $\ell$ convex:
Step~1 is replaced by the observation that the conditional expected loss of honest agents is convex
in $s$ with minimum at the Bayes action $a^*(u, t)$ (the posterior median for absolute loss), so for
a given maximum $M$ the best honest score is $\min\{a^*, M\}$, and Step~3 again chooses $M(t)$ by a
one-dimensional convex problem (under the analogues of \hyperref[ass:mono]{Assumptions~\ref*{ass:mono}}
and~\ref{ass:bayes} for $a^*$). If the score feeds an approve/reject decision with cutoff $c$, the cap
with a diffuse prior says that an agent whose trusted evidence is more than $k$ below the cutoff cannot be approved on untrusted
evidence alone, for example that a loan applicant whose verified income is more than $k$ below
the lender's threshold cannot qualify on stated income. The cap is monotone, so it preserves the ranking of agents whose scores are not
capped.

\subsection{Choosing $k$ without knowing $\pi$}

\hyperref[thm:bayes]{Theorem~\ref*{thm:bayes}} assumes the principal knows $\pi$. In practice it has at best a range.
\hyperref[tab:regret]{Table~\ref*{tab:regret}} reports the extra loss from using the allowance $k^*(\hat\pi)$ when the true
share is $\pi$.

\begin{table}[h]
\centering\small
\renewcommand{\arraystretch}{1.15}
\begin{tabular}{ccccc}
\toprule
 & \multicolumn{4}{c}{True share $\pi$} \\
\cmidrule(l){2-5}
Assumed $\hat\pi$ (allowance) & $0.05$ & $0.15$ & $0.30$ & $0.50$ \\
\midrule
$0.05$ ($k = 7.9$) & 0 & 2.4 & 10.0 & 23.1 \\
$0.15$ ($k = 5.1$) & 1.5 & 0 & 1.7 & 6.8 \\
$0.30$ ($k = 3.2$) & 4.7 & 1.2 & 0 & 1.3 \\
$0.50$ ($k = 1.9$) & 8.6 & 4.0 & 1.0 & 0 \\
\bottomrule
\end{tabular}
\caption{Extra mean squared error from using $k^*(\hat\pi)$ when the true share is $\pi$, in the
Gaussian benchmark with $\sigma_T = 8$, $\sigma_U = 5$ and a diffuse prior. For comparison, the
optimal losses are $25.7$, $33.8$, $42.0$, $50.0$, and ignoring the untrusted signal costs $64$.}
\label{tab:regret}
\end{table}

Two lessons follow. First, underestimating manipulation is costlier than overestimating it: using
$\hat\pi = 0.05$ when half of all agents manipulate adds $23.1$, while the reverse error adds $8.6$; the first
error even makes the cap worse than ignoring the untrusted signal ($50.0 + 23.1 > 64$). Second, a
middle guess is robust: with $\hat\pi = 0.30$ the extra loss is at most $4.7$ over the whole range,
and the resulting cap beats ignoring the untrusted signal at every $\pi$ in the table. A principal unsure of $\pi$
should therefore lean toward a smaller allowance.

\subsection{Calibrating $k$ from data}\label{sec:calib}

The Bayes allowance depends on two quantities that can be estimated: the share of manipulators
$\pi$ and the spread $v$ of honest discrepancies between the two signals. Consider mortgage
underwriting, where income overstatement on low-documentation loans was widespread before 2008
\cite{jiang2014,mian2017}. The lender's trusted signal $T$ is verified income (payroll records or
tax transcripts), the untrusted signal $U$ is income stated on the application, and the score is
the lender's estimate of the borrower's true income $\theta$. The cap rule says that stated income
may raise the assessed income by at most $k$ above what verified income supports.

\emph{Step 1: the honest spread.} On fully documented loans, where stated income is checked and
honest, the lender observes honest pairs $(U_0, T)$. Their covariance estimates the variance of true income
across borrowers; subtracting it from the variances of $U_0$ and $T$ gives $\sigma_U^2$ and
$\sigma_T^2$, and hence $\alpha$. In the Gaussian benchmark $W - T = \alpha(U_0 - T)$, so $v$ is
estimated by $\alpha^2$ times the sample variance of $U_0 - T$; more
generally the empirical distribution of $W - T$ on these loans is used directly in \eqref{eq:foc}
in place of the normal formula of \hyperref[cor:gauss]{Corollary~\ref*{cor:gauss}}.

\emph{Step 2: the share of manipulators.} Re-verifying a random sample of low-documentation
applications against tax records estimates $\pi$. The evidence that overstatement was concentrated
in particular markets \cite{mian2017} suggests estimating it separately by market, which is the
local share $\rho(t)$ of \hyperref[prop:select]{Proposition~\ref*{prop:select}}.

\emph{Step 3: the allowance.} The first-order condition in \hyperref[cor:gauss]{Corollary~\ref*{cor:gauss}} depends on $k$
only through $k/\sqrt{v}$, so the allowance is a fixed number of standard deviations of the honest
gap, and equivalently a percentile of the honest gap distribution. \hyperref[tab:calib]{Table~\ref*{tab:calib}} gives the
correspondence.

\begin{table}[h]
\centering\small
\renewcommand{\arraystretch}{1.15}
\begin{tabular}{ccc}
\toprule
Share of manipulators $\pi$ & Allowance $k^*/\sqrt{v}$ & Percentile of honest gaps \\
\midrule
$0.036$ & $1.28$ & $90$th \\
$0.05$ & $1.16$ & $88$th \\
$0.15$ & $0.75$ & $77$th \\
$0.30$ & $0.48$ & $68$th \\
$0.50$ & $0.28$ & $61$st \\
\bottomrule
\end{tabular}
\caption{The Bayes allowance in the Gaussian benchmark, in units of the standard deviation of the
honest gap $W - \mu(T)$, and the corresponding percentile of honest gaps (the share of honest agents
who are not capped).}
\label{tab:calib}
\end{table}

The table gives a simple diagnostic. A lender that lets stated income exceed verified income by at
most the 90th percentile of honest discrepancies is implicitly assuming that about 3.6 percent of
applicants overstate; if re-verification shows that fifteen percent do, the allowance should be
set at the 77th percentile instead. If overstaters are also weaker borrowers, as the delinquency
evidence in \cite{jiang2014} suggests, \hyperref[prop:select]{Proposition~\ref*{prop:select}} lowers the cap further. With
the sign reversed, the same steps apply to a tax authority that combines third-party-reported
income with self-reported items and uses random audits to estimate the share of underreporters.

\subsection{How the two halves of the paper fit together}

The cap answers both questions the paper asks. A principal who can estimate $\pi$ and cares about
average accuracy should use the cap with the Bayes allowance (\hyperref[thm:bayes]{Theorem~\ref*{thm:bayes}},
\hyperref[prop:select]{Propositions~\ref*{prop:select}}--\ref{prop:capcost}). A principal who instead wants to promise that
no score exceeds the verified evidence by more than $k$ is led to the same rule by
\hyperref[thm:level]{Theorem~\ref*{thm:level}}. The band is the answer to a different promise, that no agent \emph{gains}
more than $k$ by inflating, and it is the only result of the paper that departs from the cap. The
equilibrium analysis of \hyperref[sec:eq]{Section~\ref*{sec:eq}} and \hyperref[prop:capcost]{Proposition~\ref*{prop:capcost}} show that both rules
induce the same simple behavior: an agent who manipulates inflates to the kink and stops. Under the
cap every agent with $\kappa < \alpha$ does so; under the band, free manipulators always do.

%======================================================================
\section{Applications}\label{sec:apps}

\begin{center}
\renewcommand{\arraystretch}{1.25}
\begin{tabular}{lll}
\toprule
Setting & Untrusted signal & Trusted signal \\
\midrule
Hiring & r\'esum\'e, take-home assignment & on-site interview, work trial \\
Mortgage lending & stated income & verified income \\
Taxation & self-reported income & audited income \\
Insurance claims & claimed loss & adjuster inspection \\
Emissions reporting & self-reported emissions & independent measurement \\
Research evaluation & self-reported metrics & replication, independent review \\
\bottomrule
\end{tabular}
\end{center}

In each case both rules have simple descriptions. The cap: \emph{let the unverified evidence raise
the evaluation by at most $k$ above what the verified evidence supports}. The band: \emph{start from
the verified evidence and let the unverified evidence move the evaluation by at most $k/2$ in
either direction}. The allowance $k$ is a policy lever with a clear meaning, and
\hyperref[thm:bayes]{Theorems~\ref*{thm:bayes}} and~\ref{thm:k} say it should shrink as inflation becomes more common, as
it plausibly has for written work samples since the arrival of generative AI. \hyperref[sec:calib]{Section~\ref*{sec:calib}} shows
how to set it from data.

%======================================================================
\section{Conclusion and open problems}\label{sec:conclusion}

When a principal holds verified evidence, the right response to manipulable evidence is not to
reweight it but to bound its influence. When some agents manipulate freely, the cap rule is
Bayes-optimal, with an allowance determined by the share of manipulators and the
informativeness of the untrusted evidence. The cap survives selection into manipulation, bounded
scales, and costly manipulation within the cap family. As worst-case guarantees, level integrity again
leads to the cap rule, and gain integrity leads to a band rule that is a robust estimator in
Huber's sense. The band rule preserves investment
incentives up to the allowance, and the allowance should fall as manipulation spreads.

Several questions remain open.
\begin{enumerate}[itemsep=3pt]
\item \textbf{Costly manipulation.} \hyperref[prop:capcost]{Proposition~\ref*{prop:capcost}} gives the best cap when
manipulation is costly; whether a cap is the best shape of all in that case is open.
\item \textbf{Multidimensional evidence.} With several trusted and untrusted signals, is the
optimal rule a projection of the efficient estimate onto a convex set, as in the
one-dimensional case?
\item \textbf{Evidence.} Estimate the cost distribution of manipulation, and hence $\pi$, from
settings in which the same agents produce both kinds of evidence.
\end{enumerate}

%======================================================================


\begin{thebibliography}{99}\small
\bibitem{armstrong2025} T.~B.~Armstrong, P.~Kline, and L.~Sun, Adapting to misspecification,
\emph{Econometrica} 93(6) (2025), 1981--2005.
\bibitem{avenhaus2002} R.~Avenhaus, B.~von Stengel, and S.~Zamir, Inspection games, in
R.~J.~Aumann and S.~Hart (eds.), \emph{Handbook of Game Theory with Economic Applications},
Vol.~3, Elsevier, 2002, 1947--1987.
\bibitem{ball2025} I.~Ball, Scoring strategic agents, \emph{American Economic Journal:
Microeconomics} 17(1) (2025), 97--129.
\bibitem{benporath2014} E.~Ben-Porath, E.~Dekel, and B.~L.~Lipman, Optimal allocation with
costly verification, \emph{American Economic Review} 104(12) (2014), 3779--3813.
\bibitem{bergemann2005} D.~Bergemann and S.~Morris, Robust mechanism design,
\emph{Econometrica} 73(6) (2005), 1771--1813.
\bibitem{charikar2017} M.~Charikar, J.~Steinhardt, and G.~Valiant, Learning from untrusted data,
in \emph{Proceedings of the 49th Annual ACM SIGACT Symposium on Theory of Computing (STOC)}, 2017,
47--60.
\bibitem{dasgupta2025} S.~Dasgupta and Z.~Xia, Screening knowledge with verifiable evidence,
working paper, 2025.
\bibitem{efronmorris1971} B.~Efron and C.~Morris, Limiting the risk of Bayes and empirical Bayes
estimators---Part~I: The Bayes case, \emph{Journal of the American Statistical Association}
66(336) (1971), 807--815.
\bibitem{frankel2022} A.~Frankel and N.~Kartik, Improving information from manipulable data,
\emph{Journal of the European Economic Association} 20(1) (2022), 79--115.
\bibitem{greenlaffont1986} J.~R.~Green and J.-J.~Laffont, Partially verifiable information and
mechanism design, \emph{Review of Economic Studies} 53(3) (1986), 447--456.
\bibitem{hardt2016} M.~Hardt, N.~Megiddo, C.~Papadimitriou, and M.~Wootters, Strategic
classification, in \emph{Proceedings of the 2016 ACM Conference on Innovations in Theoretical
Computer Science}, 2016, 111--122.
\bibitem{hart2017} S.~Hart, I.~Kremer, and M.~Perry, Evidence games: truth and commitment,
\emph{American Economic Review} 107(3) (2017), 690--713.
\bibitem{huber1964} P.~J.~Huber, Robust estimation of a location parameter, \emph{Annals of
Mathematical Statistics} 35(1) (1964), 73--101.
\bibitem{jiang2014} W.~Jiang, A.~A.~Nelson, and E.~Vytlacil, Liar's loan? Effects of origination
channel and information falsification on mortgage delinquency, \emph{Review of Economics and
Statistics} 96(1) (2014), 1--18.
\bibitem{kartik2009} N.~Kartik, Strategic communication with lying costs, \emph{Review of
Economic Studies} 76(4) (2009), 1359--1395.
\bibitem{kleinberg2020} J.~Kleinberg and M.~Raghavan, How do classifiers induce agents to
invest effort strategically?, \emph{ACM Transactions on Economics and Computation} 8(4) (2020),
Article 19.
\bibitem{mian2017} A.~Mian and A.~Sufi, Fraudulent income overstatement on mortgage applications
during the credit expansion of 2002 to 2005, \emph{Review of Financial Studies} 30(6) (2017),
1832--1864.
\bibitem{perezrichet2022} E.~Perez-Richet and V.~Skreta, Test design under falsification,
\emph{Econometrica} 90(3) (2022), 1109--1142.
\bibitem{perezrichet2024} E.~Perez-Richet and V.~Skreta, Score-based mechanisms, preprint, arXiv:2403.08031, 2024.
\bibitem{perote2004} J.~Perote and J.~Perote-Pe\~na, Strategy-proof estimators for simple
regression, \emph{Mathematical Social Sciences} 47(2) (2004), 153--176.
\bibitem{spence1973} M.~Spence, Job market signaling, \emph{Quarterly Journal of Economics} 87
(1973), 355--374.
\end{thebibliography}
\end{document}